\documentclass[letterpaper]{article}
\usepackage[T1]{fontenc}
\usepackage{lmodern}
\usepackage{textcomp}
\usepackage[margin=1in]{geometry}
\usepackage{setspace}
\usepackage{authblk}
\usepackage{graphicx}
\usepackage{amsmath}
\usepackage{booktabs,tabularx,array,longtable,pdflscape}
\usepackage{float}
\usepackage{chemformula}
\usepackage{etoolbox}
\usepackage[labelfont=bf,labelsep=period,font=small]{caption}
\usepackage[articletitle=true,biblabel=fullstop,journal=langd5]{achemso}
\usepackage{xcolor}
\definecolor{linkblue}{RGB}{0,0,255}
\usepackage{pdfpages}
\usepackage[colorlinks=true,linkcolor=linkblue,urlcolor=linkblue,citecolor=black]{hyperref}
\newfloat{scheme}{htbp}{los}
\floatname{scheme}{Scheme}
\newfloat{chart}{htbp}{loc}
\floatname{chart}{Chart}
\newfloat{graph}{htbp}{loh}
\floatname{graph}{Graph}
\AtBeginEnvironment{table}{\setstretch{1}}
\AtBeginEnvironment{figure}{\setstretch{1}}
\AtBeginEnvironment{longtable}{\setstretch{1}}

\title{MixIsoBench: An Open Library of Mixture Isotherm Models for Automated and Reproducible Prediction of Binary Gas Adsorption}
\author[1,2]{Yongchul G. Chung\textsuperscript{*}}
\author[3]{Tyler R. Josephson}
\affil[1]{School of Chemical Engineering, Pusan National University, Busan 46241, Republic of Korea}
\affil[2]{Graduate School of Data Science, Pusan National University, Busan 46241, Republic of Korea}
\affil[3]{Department of Chemical, Biochemical and Environmental Engineering, University of Maryland, Baltimore County, Baltimore, Maryland 21250, United States}
\date{\textsuperscript{*}Email: drygchung@gmail.com}

\begin{document}
\maketitle
\begin{abstract}
The design of adsorption processes for gas separation requires the component loadings of gas mixtures at all temperatures, pressures, and compositions in the bed. Binary adsorption data are scarce, so these loadings are usually predicted from pure-component isotherms with one of many mixture isotherm models, each published with its own pure-component isotherm equation, fitting procedure, and notation. Without binary data, it is not known which model is more accurate for a given adsorbent. Here, we report MixIsoBench, an open library of 64 mixture isotherm models published from 1931 to 2025. We implemented each model from its source paper, tested it against that paper, and found 19 errors and inconsistencies in the source papers. A command-line tool and a browser-based workbench run the resulting 114 workflows on the same pure-component isotherms, screen them for thermodynamic stability and consistency, and form a consensus of the retained models with a band of their spread. For CO\textsubscript{2}/N\textsubscript{2} on ZSM-5, the selectivities of the retained models spanned a median factor of 1.6, and the consensus predicted the measured selectivities with a median error of 0.12 or less in $\ln S$. On CALF-20, they spanned a factor of 10, and calibrating the consensus with one measured binary data point reduced its median error in $\ln S$ from 0.61 to 0.07. A wide band, computed from the pure-component isotherms alone, shows that binary measurements are needed, and a narrow band shows that the models agree but not that they are accurate. We envisage MixIsoBench being used by materials scientists, chemists, and chemical engineers who develop porous materials for gas separation, to understand how gas mixtures adsorb in their materials. We will continue to add models and to improve the tools, to make multicomponent adsorption modeling more accessible to experimentalists and to researchers in related fields.
\end{abstract}
\clearpage

\section{Introduction}

In adsorptive gas separations, such as hydrogen purification, air separation, and CO\textsubscript{2} capture, the components of the feed compete for the same adsorption sites.\cite{Ruthven1994,Sircar2002,SanzPerez2016}
The design of these processes and the ranking of adsorbents by process performance rest on the component loadings throughout the bed.\cite{Haghpanah2013,Leperi2019,Burns2020,Farmahini2021}
Binary adsorption equilibria are difficult to measure,\cite{Talu1998} so these loadings are usually predicted from pure-component isotherms with a mixture isotherm model, and the choice of model alone can change the predicted performance. In a process model of direct air capture, two of three models of CO\textsubscript{2}/H\textsubscript{2}O co-adsorption predicted a working capacity approximately 50\% larger than the third.\cite{Young2021}

Mixture isotherm models go back to 1931, when Markham and Benton extended the Langmuir isotherm to gas mixtures.\cite{Langmuir1918,Swenson2019,Markham1931}
Later models describe the adsorbed phase as an ideal adsorbed solution\cite{Myers1965,Walton2015} or a nonideal adsorbed solution with activity coefficients (real adsorbed solution theory, RAST),\cite{Kaur2019,Tun2020,Vyawahare2023} a lattice with multisite occupancy,\cite{Nitta1984} multilayers\cite{Hill1946,Hamid2024,Wilkins2025} or a two-dimensional fluid,\cite{Zhou1994} and the interest in CO\textsubscript{2} capture continues to bring new ones.\cite{Hamid2022,Dilipkumar2025,Ran2025,Zhang2026}
The ideal adsorbed solution theory (IAST), in wide use since 1965, fails when the adsorbed phase is not ideal or when the components are segregated in different regions of the pores.\cite{Cessford2012,Swisher2013}
Which of these assumptions holds for a given adsorbent is usually tested against binary data. Measured binary isotherms have been collected in BISON-20, which holds more than 900 experiments on 125 binary mixtures and 333 adsorbents, still far fewer than the available pure-component isotherms.\cite{Cai2021}

The mixture isotherm models, by contrast, remain scattered across the literature. Each was published with its own pure-component isotherm equation, fitting procedure, test systems, and notation. The gas pair and the adsorbent rule out some models, such as IAST for a nonideal adsorbed phase and models with equivalent sites for an adsorbent with strong binding sites, but they do not show which of the remaining models is more accurate. A model is therefore usually adopted from a study of a similar system, or modified, and whether the pure-component isotherms are sufficient to predict the mixture loadings stays unknown. Agents built on large language models, which can search the literature and call computational tools,\cite{Boiko2023,Bran2024,Wang2023} now make it practical to collect these models and to implement each from its source paper.

\begin{figure}[H]
\centering
\includegraphics[width=5.90in]{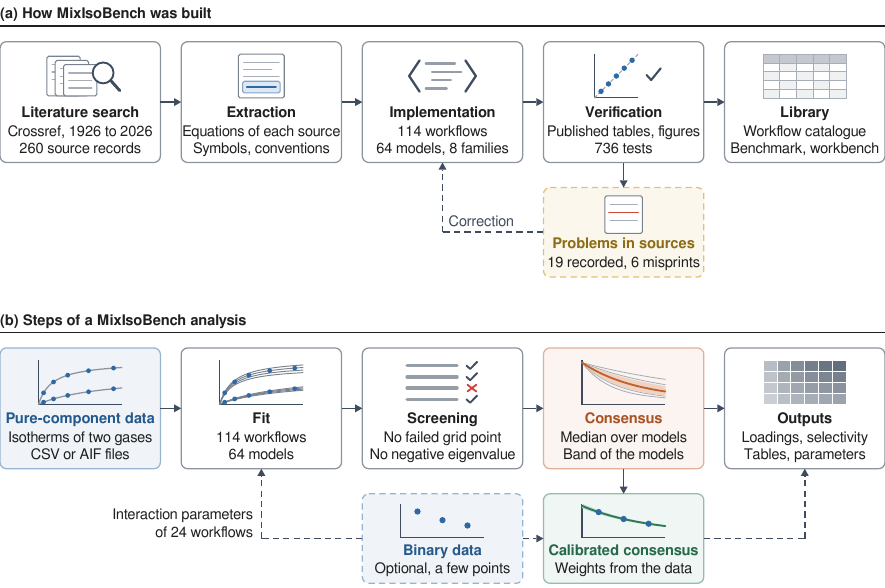}
\caption{Construction of MixIsoBench (a) and steps of an analysis (b). Dashed paths apply when measured binary data points are given: these points are used to fit the binary interaction parameters of 24 workflows and to weight the retained workflows in the calibrated consensus. Plots in the boxes are schematic. AIF, adsorption information file.}
\label{fig:overview}
\end{figure}

In this work, we developed MixIsoBench, an open library of these mixture isotherm models (\hyperref[fig:overview]{Figure~\ref*{fig:overview}}). We directed an AI agent that surveyed the literature and implemented 64 models from their source papers, with tests against published tables, figures, and limiting cases. Combined with pure-component isotherm equations and fitting procedures, the models give 114 workflows. A command-line tool and a browser-based workbench run the workflows on the same pure-component isotherms, screen them for thermodynamic stability and consistency, and form a consensus of the retained models with a band of their spread. We tested MixIsoBench on CO\textsubscript{2}/N\textsubscript{2} adsorption on ZSM-5 and CALF-20, for which binary isotherms have been measured.\cite{Hefti2015,Nguyen2022} The band, computed from the pure-component isotherms alone, was narrow on ZSM-5, where the consensus predicted the reported selectivities with a median error of 0.12 or less in $\ln S$. On CALF-20 it was wide, mainly because the model families disagreed, and calibrating the consensus with one measured binary data point reduced this error from 0.61 to 0.07.

\section{Computational Methods}

\subsection{Library of mixture isotherm models}

\begin{figure}[H]
\centering
\includegraphics[width=6.5in]{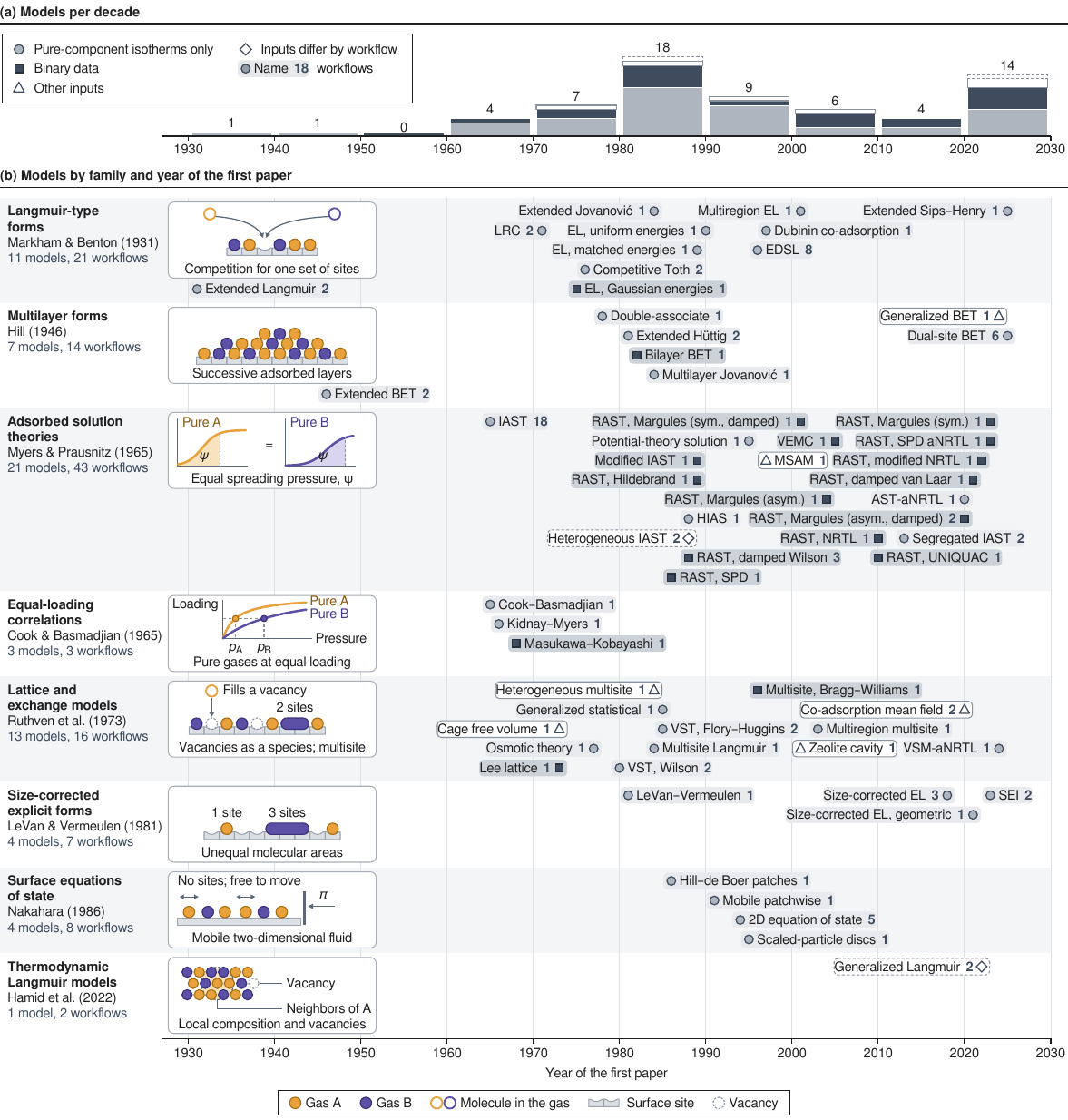}
\caption{The 64 models of the library. (a) Models by decade of the first paper and by the input that their workflows need. (b) Models by family and year of the first paper; bold number, number of workflows of the model. $\psi$, reduced spreading pressure; $\pi$, spreading pressure. Abbreviations: AST, adsorbed solution theory; EL, extended Langmuir; LRC, loading-ratio correlation; EDSL, extended dual-site Langmuir; IAST, ideal adsorbed solution theory; HIAS, heterogeneous ideal adsorbed solution; RAST, real adsorbed solution theory; SPD, spreading-pressure-dependent; NRTL, non-random two-liquid model; aNRTL, adsorption NRTL; UNIQUAC, universal quasichemical model; MSAM, multispace adsorption model; VEMC, virial excess mixing coefficient model; VST, vacancy solution theory; VSM, vacancy solution model; BET, Brunauer--Emmett--Teller; SEI, segregated explicit isotherm.}
\label{fig:history}
\end{figure}

\begin{figure}[H]
\centering
\includegraphics[width=5.90in]{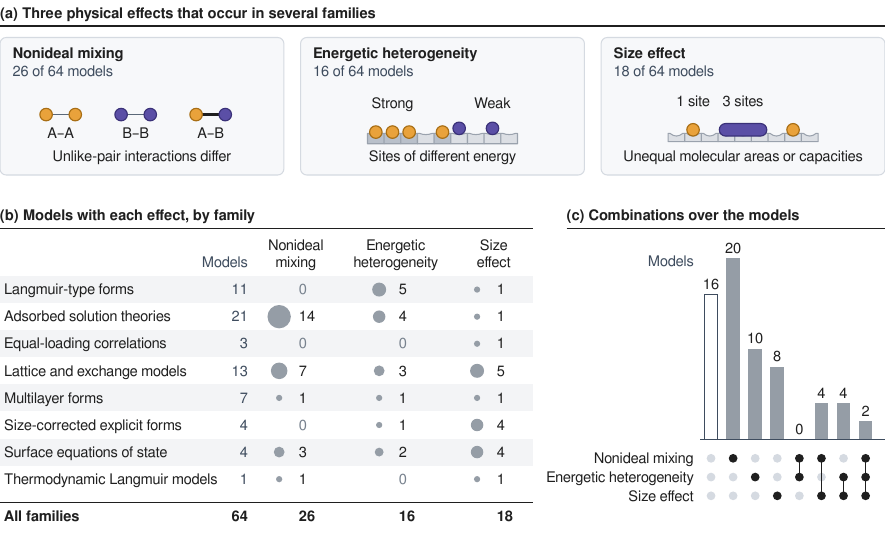}
\caption{Three physical effects that occur in several families. (a) Schematics; gold and indigo discs are the two gases. (b) Number of models with each effect in each family (circle area). A model includes an effect if one of its workflows includes it. (c) Number of models in each combination of the effects; none, no explicit term for any of the three effects.}
\label{fig:attributes}
\end{figure}

A model of the library is a mixture isotherm equation or a named variant of one; for example, each activity coefficient model of RAST is a separate model. A workflow is a model with its pure-component isotherm equations and fitting procedures. The benchmark tests each workflow that needs only the pure-component isotherms. The 64 models form eight families (\hyperref[fig:history]{Figure~\ref*{fig:history}}, \textcolor{linkblue}{Table~S3}). Three physical effects occur in several families: nonideal mixing in the adsorbed phase, an explicit description of energetic heterogeneity, and an explicit term or input for unequal molecular sizes or saturation capacities (\hyperref[fig:attributes]{Figure~\ref*{fig:attributes}}). Sixteen models include none of the three (\hyperref[fig:attributes]{Figure~\ref*{fig:attributes}c}). They rest on competition for one set of equivalent sites, an ideal adsorbed solution, an equal-loading correlation or multilayer adsorption, and heterogeneity enters them only through the pure-component isotherm equation, such as the Toth, Sips, or Dubinin--Astakhov equation.

\subsection{Construction of the library}

The library was built with an AI agent (Claude, Anthropic) under our direction (\hyperref[fig:overview]{Figure~\ref*{fig:overview}a}). We set the scope (the equilibrium adsorption of binary gas mixtures) and decided which models enter the library and how they are grouped into families. The agent searched the literature, screened the titles, implemented each mixture isotherm equation in code from its source paper, and wrote tests that compare the code with the published tables and figures. The searches, the screened titles, and the source catalogue are part of the repository.

Three searches of Crossref covered 1926 to 2026 with keyword queries, date intervals, and the reference lists and citations of seed papers and reviews (\textcolor{linkblue}{Section~S1}). Of the 260 records of the source catalogue, 64 give the models of the library. The others are comparisons, data sets, pure-component isotherm equations, and models that need inputs other than the pure-component isotherms or give only the total loading. Two models of the library predate 1965: the extended Langmuir model of 1931\cite{Markham1931} and the extended single-site Brunauer--Emmett--Teller (BET) model, which is the ideal-solution case of the mixture BET theory of Hill (1946).\cite{Hill1946} \textcolor{linkblue}{Section~S1} describes the other mixture theories of 1946 to 1953 and how they were treated.

The test suite has 736 tests in 73 files. Forty-three of the files compare the code with a numbered table, figure, or equation of a source. Other tests check that a component at zero fugacity has zero loading and that the model then reduces to the pure-component isotherm of the other component, that a model reduces to a simpler model for limiting parameter values, and that the result does not depend on the order of the gases.

The comparison with the source papers found 19 errors and inconsistencies (\textcolor{linkblue}{Table~S2}). Six are misprinted equations. For five of them, the code uses a form fixed by a limit or by other equations of the same paper, by another paper, or by a numerical solution that avoids the misprinted equation. Some source papers are also incomplete: they give the equations of a model but not every choice that a calculation from pure-component isotherms needs, such as the fitting procedure, the root of a polynomial, or a constraint on the parameters. Where a model needs such a choice, its implementation makes it and documents it in the module documentation.

The library is stored in machine-readable tables, which give for each workflow the family, the mixture and pure-component isotherm equations, the fitting procedure, the inputs, the source with its DOI, and the three physical effects; \textcolor{linkblue}{Table~S3} summarizes the models and workflows by family. The documentation of each module gives the equations with the equation numbers of the source and the choices that the source does not make.

\subsection{Pure-component isotherm fits}

The parameters of each pure-component isotherm equation are fitted by least squares to the absolute loadings of each gas at the temperature at which the binary data points are evaluated. The residuals of a gas are divided by its largest loading, or by the norm of its loadings when the two gases are fitted together. The parameters are fitted as logarithms within bounds from several fixed initial values, and the fit with the smallest sum of squared residuals is kept. When the two sites of a dual-site fit are not identifiable from the data, the two sites are treated as one site with its saturation capacity split equally. In the BET models, the saturation fugacity, at which the multilayer loading diverges, is kept above the largest fugacity of the pure-component data. Fits at several temperatures, with one adsorption energy for each site, are used only where stated.

The fitting procedure of a workflow sets which parameters the two gases share. A free fit treats each gas alone, and a common fit gives the two gases one saturation capacity. The site-pairing fits of the dual-site Langmuir (DSL) and dual-site BET workflows share the saturation capacities of the sites. They pair the high-affinity sites of the two gases (perfect positive correlation of the site energies, PP) or the high-affinity site of one gas with the low-affinity site of the other (perfect negative correlation, PN), or give the second gas one affinity constant on both sites (equal energy sites, EES). Three sequential workflows follow Nguyen et al.\cite{Nguyen2022} They fit the DSL isotherm of the gas with the larger Henry's law constant and then only the affinity constant of the other gas, whose saturation capacity is the total saturation capacity of the first gas. They place the other gas on both sites (EES), on the site of higher affinity (perfect positive, PP) or on the site of lower affinity (perfect negative, PN).

\subsection{Workflows and analysis grid}

Of the 114 workflows of the library, 24 need binary calibration data and one needs dew-point data. The other 89 were run on each data set, and seven of these need an input that the data sets do not give (molecular area ratios, a shared saturation capacity, or model parameters specific to the material and temperature). The benchmark tests predictions from the pure-component isotherms, so the 24 workflows with binary interaction parameters were not run. With measured binary data points, the command-line tool fits their binary interaction parameters to the points given for calibration and predicts the others. Each data set is analyzed on a grid of 17 total pressures and of CO\textsubscript{2} mole fractions in the gas phase from 0.01 to 0.99. The pressures are spaced logarithmically from half the lowest to the highest pressure of the measured data points. Curves at pressures between the grid pressures are interpolated in $\ln P$.

\subsection{Stability and symmetry tests}

Each workflow is tested with the pure-component isotherms alone, before any comparison with binary data. Both tests follow from the Gibbs adsorption equation of a binary mixture at constant temperature,\cite{Myers1965}
\begin{equation}
d\psi = q_1 \, d\ln f_1 + q_2 \, d\ln f_2 ,
\label{eq:gibbsads}
\end{equation}
where $\psi = A\pi/RT$ is the reduced spreading pressure, $\pi$ the spreading pressure and $A$ the gravimetric surface area of the adsorbent. Eq~\ref{eq:gibbsads} makes $\psi$ a thermodynamic potential of the adsorbed phase, and each loading is a partial derivative of it, $q_i = \partial \psi/\partial \ln f_i$. The tests use the Jacobian matrix
\begin{equation}
J_{ij} = \frac{\partial q_i}{\partial \ln f_j} = \frac{\partial^2 \psi}{\partial \ln f_i \, \partial \ln f_j}, \qquad i, j = 1, 2,
\label{eq:J}
\end{equation}
which gives the change of the loading $q_i$ of component $i$ when the fugacity $f_j$ of component $j$ rises by a small fraction. A model derived from one function $\psi$ or from a grand partition function passes the symmetry test. A model that gives $q_1$ and $q_2$ as two separate equations does not always pass it (\textcolor{linkblue}{Section~S2}).

The stability test checks the local stability of the adsorbed phase. In a stable phase, $\psi$ is a convex function of $\ln f_1$ and $\ln f_2$, so $J$ is positive semidefinite. In molecular terms, $J_{ij}$ is proportional to the covariance of the numbers of adsorbed molecules of components $i$ and $j$ in the grand canonical ensemble,\cite{Kirkwood1951} and a covariance matrix is positive semidefinite. For a symmetric $J$, a negative eigenvalue means that the model describes an unstable adsorbed phase that can separate into two phases, and the loading that it gives there is not the equilibrium loading. For a nonsymmetric $J$, the test below checks that $\sum_i \Delta q_i \, \Delta \ln f_i$ is not negative for any small change of the fugacities, a condition that every stable phase obeys; a strongly nonsymmetric $J$ can fail it although $J_{11}$, $J_{22}$, and the determinant of $J$ are positive.

$J$ is calculated by central differences, with steps of $\pm 0.001$ in $\ln f_j$, at every second grid point in pressure and in composition. A grid point is tested where the workflow gives the four perturbed loadings. The stability test excludes a workflow if its calculation fails at a grid point, if it gives no value at any grid point, or if the smallest eigenvalue of the symmetric part of $J$, $(J + J^\mathsf{T})/2$, is below $-10^{-4}$ times the largest $|J_{ij}|$ at a tested grid point. This tolerance exceeds the truncation error of the central differences. A workflow that interpolates tabulated pure-component data gives no value where it needs these data beyond their range, and it is excluded only if this holds at every grid point.

The symmetry test checks that the two loadings come from one function $\psi$. The mixed second derivatives in eq~\ref{eq:J} are equal (a Maxwell relation), so
\begin{equation}
J_{12} = J_{21},
\label{eq:gibbs}
\end{equation}
that is, a small relative increase in the fugacity of N\textsubscript{2} changes the CO\textsubscript{2} loading by as much as the same relative increase in the fugacity of CO\textsubscript{2} changes the N\textsubscript{2} loading. For the extended Langmuir model, $J_{12}/J_{21}$ is the ratio of the two saturation capacities, so eq~\ref{eq:gibbs} holds only for equal saturation capacities. If $J_{12} \ne J_{21}$, the spreading pressure of the mixture depends on the path along which eq~\ref{eq:gibbsads} is integrated (\textcolor{linkblue}{Section~S2}). The stability test uses only the symmetric part of $J$ and does not test this directly. The symmetry test therefore excludes a workflow if $|J_{12} - J_{21}|$ is more than 0.1\% of the largest $|J_{ij}|$ at a tested grid point, far above the relative difference of less than $10^{-7}$ in the symmetric workflows of the CALF-20 data. The symmetry test is optional. Screening was run with and without it, and the figures and tables use the stability test alone unless stated otherwise.

\subsection{Consensus and errors}

The retained workflows are combined so that each model has the same weight, because the workflows of one model differ only in their pure-component isotherm fits. At each grid point, the median over the retained workflows of model $m$ gives the model median $q_{i,m}$, and the consensus loading is the median over the models,
\begin{equation}
q_i^\mathrm{c} = \operatorname*{median}_m \, q_{i,m}.
\label{eq:consensus}
\end{equation}
The band spans the 16th to 84th percentiles of the model medians, $q_i^{16}$ to $q_i^{84}$. For a normal distribution these percentiles lie one standard deviation below and above the mean, so the band plays the role of $\pm 1\sigma$ over the models without being dominated by a few outlying models. The same rule applied to the selectivity
\begin{equation}
S = \frac{x_1/x_2}{y_1/y_2},
\label{eq:S}
\end{equation}
where $x_i$ and $y_i$ are the mole fractions of component $i$ in the adsorbed phase and in the gas phase, gives the consensus selectivity and its band, $S_{16}$ to $S_{84}$. The band width $S_{84}/S_{16}$ is the factor that separates the selectivities of the models: a width of 1 means that they agree, and a width of 2 means that the 84th percentile is twice the 16th.

Predictions at a measured data point use the total pressure, gas-phase composition, and temperature of that data point. The error of component $i$ over the $n$ measured data points is
\begin{equation}
\bar e_i = \frac{1}{n} \sum_{k=1}^{n} \left| \ln \frac{q_{i,k}^\mathrm{pred}}{q_{i,k}^\mathrm{meas}} \right|, \qquad \bar e_q = \frac{\bar e_{\mathrm{CO_2}} + \bar e_{\mathrm{N_2}}}{2},
\label{eq:eq}
\end{equation}
and the error of the selectivity is
\begin{equation}
\tilde e_S = \operatorname*{median}_k \left| \ln \frac{S_k^\mathrm{pred}}{S_k^\mathrm{meas}} \right|.
\label{eq:eS}
\end{equation}
A logarithmic error counts a prediction that is too high by a factor and one that is too low by the same factor alike, and it gives the small N\textsubscript{2} loadings the same weight as the large CO\textsubscript{2} loadings. For small errors it is close to the relative error: $\bar e_q = 0.10$ corresponds to approximately 10\%, and $\tilde e_S = 0.69$ to a factor of 2 ($\ln 2 = 0.69$). The median in eq~\ref{eq:eS} keeps one data point with a very small measured N\textsubscript{2} loading from dominating the selectivity error. A model is ranked by its retained workflow with the smallest $\bar e_q$. The model of rank 1 is the most accurate model of a data set.

\subsection{Calibration with binary data points}

The calibrated consensus weights each retained workflow $w$ by
\begin{equation}
W_w = p_w \exp\left[-\frac{1}{2} \sum_{i} \sum_{k} \left( \frac{r_{iwk}}{s_i} \right)^2 \right], \qquad r_{iwk} = \ln \frac{q_{iwk}^\mathrm{pred}}{q_{ik}^\mathrm{meas}},
\label{eq:weight}
\end{equation}
where the sums run over the two gases and the measured data points used for calibration, and $s_i = 0.10$ is the relative uncertainty of the measured loadings. The exponential is the likelihood of the measured loadings if the residuals in $\ln q$ are independent and normally distributed with standard deviation $s_i$. The prior $p_w$ gives each model the same weight, shared among its retained workflows. The calibrated prediction is the weighted geometric mean of the predictions, and its band is the weighted 16th to 84th percentiles. The best single model selected with a set of data points is the retained workflow with the smallest $\bar e_q$ at those data points. Calibration and model selection were cross-validated with every subset of one or two data points and with all data points but one. The errors were taken at the validation data points, that is, the data points that were not used.

\subsection{Workbench}

\begin{figure}[H]
\centering
\includegraphics[width=5.45in]{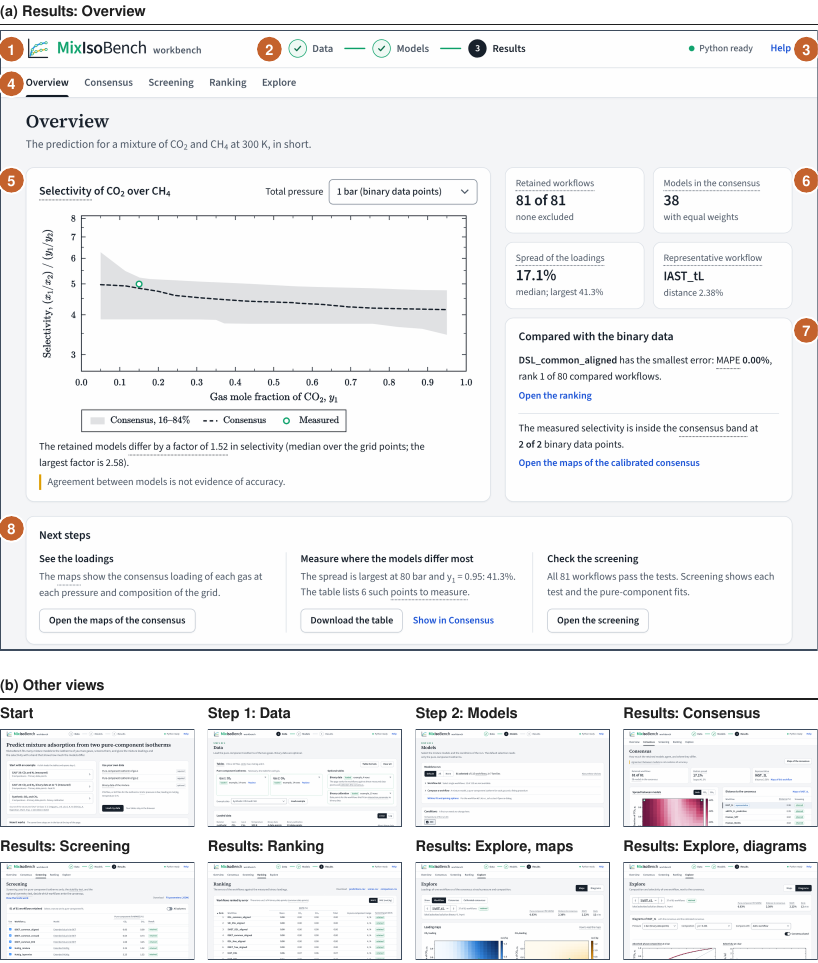}
\caption{MixIsoBench workbench after a run of its synthetic CO\textsubscript{2}/CH\textsubscript{4} example with the default selection of 81 workflows. (a) Overview of the results: (1) logo, which opens the start view; (2) the three steps; (3) help with the definitions of the terms; (4) sections of the results; (5) consensus selectivity with its band and the measured selectivity at one total pressure; (6) numbers of retained workflows and models, spread of the loadings, and representative workflow; (7) workflow with the smallest MAPE at the measured binary data points, and number of measured selectivities inside the band; (8) links to the loading maps, the suggested measurement points, and the screening. (b) Other views; \textcolor{linkblue}{Table~S4} lists their functions. MAPE, mean absolute percentage error.}
\label{fig:workbench}
\end{figure}

MixIsoBench is a Python package (Python 3.10 or later, with NumPy and SciPy) with a command-line tool and a workbench (\hyperref[fig:workbench]{Figure~\ref*{fig:workbench}}). The workbench is a single web page that runs the package in the browser with Pyodide, so its fits and error metrics are those of the command-line tool, and the user's data stay in the browser. An analysis has three steps. In Data, the user gives the two pure-component isotherms (as tables of temperature, fugacity, and absolute loading or as adsorption information files\cite{Evans2021}) and, optionally, binary data points with measured loadings. In Models, the user selects the grid and the workflows, by default those that need only the pure-component isotherms, and can compose a workflow that is not in the library from a mixture isotherm model, a pure-component isotherm equation for each gas, and a fitting procedure. The workbench then fits and screens the workflows and calculates the loadings and selectivities of each workflow and of the consensus, with its band, over the grid. Results gives the consensus, the screening, and maps and diagrams for each workflow and, with measured binary loadings, ranks the workflows by the mean absolute percentage error and gives the calibrated consensus (\textcolor{linkblue}{Section~S3}, \textcolor{linkblue}{Table~S4}).

Among the outputs, the representative workflow is the retained workflow whose loadings deviate least from the consensus over the grid. It is a single model with predictions close to the consensus and can be used where one model is needed. The suggested measurement points are grid points where the loading band is widest, distributed over the composition range, and a binary measurement there discriminates most between the models. The benchmark results of this work use the logarithmic errors of eqs~\ref{eq:eq} and \ref{eq:eS}.

For a user who reports an IAST selectivity, the workbench gives the selectivity of one IAST workflow, by default IAST with dual-site Langmuir fits, with the band of the consensus selectivity, $S_{16}$ to $S_{84}$, and counts the grid points at which it lies inside, above, or below the band. The band leaves out about a third of the model medians by construction, so a selectivity outside it does not by itself show that IAST is inaccurate. A wide band shows that the pure-component isotherms are not sufficient to predict the selectivity, and the IAST value is then reported with the band or checked against a few binary data points.

\subsection{Benchmark data sets}

For CALF-20, the pure-component isotherms and the binary data points were taken from the Supporting Information spreadsheet of Nguyen et al.\cite{Nguyen2022} with unit conversion only. The binary data points were measured by dynamic column breakthrough at 295.15 K and are evaluated with the pure-component isotherms at 298.15 K, the nearest temperature of the pure-component data. For ZSM-5, the pure-component isotherms at 25 and 45 \textdegree C and the binary data points were taken from the supplementary tables of Hefti et al.\cite{Hefti2015} These tables give excess loadings, which were converted to absolute loadings with the adsorbed-phase densities of that paper (\textcolor{linkblue}{Section~S4}). In all data sets, CO\textsubscript{2} is component 1 and N\textsubscript{2} component 2, and the gas phase is treated as ideal, so the fugacity of each component equals its partial pressure. Near-replicate pairs in \hyperref[tab:datasets]{Table~\ref*{tab:datasets}} are data points whose total pressures differ by less than 1 bar and CO\textsubscript{2} mole fractions by less than 0.01.

\begin{table}[H]
\caption{CO\textsubscript{2}/N\textsubscript{2} data sets of the benchmark.}
\label{tab:datasets}
\small
\begin{tabularx}{\textwidth}{>{\raggedright\arraybackslash}X >{\raggedright\arraybackslash}p{1.05in} >{\raggedright\arraybackslash}p{1.25in} >{\raggedright\arraybackslash}p{1.25in}}
\toprule
 & CALF-20, 25 °C & ZSM-5, 25 °C & ZSM-5, 45 °C \\
\midrule
\multicolumn{4}{l}{\textbf{Source}} \\
Source of the data & Nguyen et al.\cite{Nguyen2022} & Hefti et al.\cite{Hefti2015} & Hefti et al.\cite{Hefti2015} \\
Obtained from & Supporting Information spreadsheet, sheets Fig.2 and Fig.7 & Supplementary tables, sections 1.1, 1.2, and 2.1 & Supplementary tables, sections 1.1, 1.2, and 2.1 \\
Adsorbent & Structured CALF-20 & ZSM-5 & ZSM-5 \\
Loading basis & As reported & Absolute, converted from excess\textsuperscript{\emph{a}} & Absolute, converted from excess\textsuperscript{\emph{a}} \\
\addlinespace
\multicolumn{4}{l}{\textbf{Pure-component isotherms used}} \\
\quad Method & Volumetric & Gravimetric & Gravimetric \\
\quad Temperature (K) & 298.15 & 298.15 & 318.15 \\
\quad Points, CO\textsubscript{2} & 124 & 26 & 18 \\
\quad Points, N\textsubscript{2} & 30 & 15 & 11 \\
\quad Fugacity range, CO\textsubscript{2} (bar) & 0.000481 to 1.14 & 0.041 to 10 & 0.051 to 10 \\
\quad Fugacity range, N\textsubscript{2} (bar) & 0.00813 to 1.13 & 0.1 to 10 & 0.246 to 9.9 \\
\quad Largest loading, CO\textsubscript{2} (mol/kg) & 3.10 & 2.38 & 2.11 \\
\quad Largest loading, N\textsubscript{2} (mol/kg) & 0.275 & 0.871 & 0.678 \\
\addlinespace
\multicolumn{4}{l}{\textbf{Binary data points}} \\
\quad Method & Dynamic column breakthrough & Gravimetric and chromatographic, closed system & Gravimetric and chromatographic, closed system \\
\quad Temperature (K) & 295.15\textsuperscript{\emph{b}} & 298.15 & 318.15 \\
\quad Data points & 7 & 10 & 13 \\
\quad Near-replicate pairs & 0 & 1 & 4 \\
\quad Total pressure (bar) & 0.97 & 1.2 to 10.0 & 1.2 to 10.1 \\
\quad CO\textsubscript{2} mole fraction in the gas phase & 0.05 to 0.80 & 0.13 to 0.73 & 0.16 to 0.73 \\
\bottomrule
\end{tabularx}

\footnotesize \textsuperscript{\emph{a}}Converted from the reported excess loadings. \textsuperscript{\emph{b}}Evaluated with the pure-component isotherms at 298.15 K.
\end{table}

\section{Results and Discussion}

\subsection{Stability and symmetry tests}

\begin{figure}[H]
\centering
\includegraphics[width=5.90in]{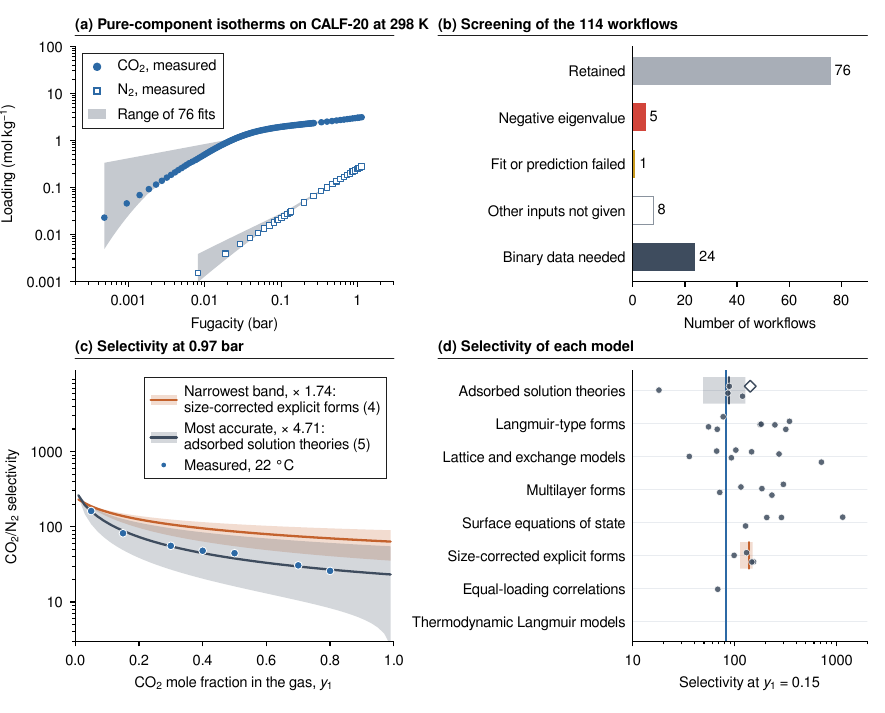}
\caption{MixIsoBench applied to CO\textsubscript{2}/N\textsubscript{2} on structured CALF-20 at 298 K. (a) Pure-component isotherms and the range of the fits of the retained workflows. (b) Screening of the workflows; other inputs not given include the workflow that needs dew-point data. (c) Selectivity at 0.97 bar: consensus and band of the family with the narrowest band from the pure-component isotherms alone (orange) and of the family with the smallest selectivity error (grey), with the measured selectivities; value after $\times$, median band width $S_{84}/S_{16}$ over the analysis grid; in parentheses, number of retained models. (d) Selectivity of each retained model at $y_1 = 0.15$, by family, with the bands of the two families of (c); open diamond, IAST; blue line, measured value. Data: ref \citenum{Nguyen2022}.}
\label{fig:calf}
\end{figure}

\begin{figure}[H]
\centering
\includegraphics[width=5.90in]{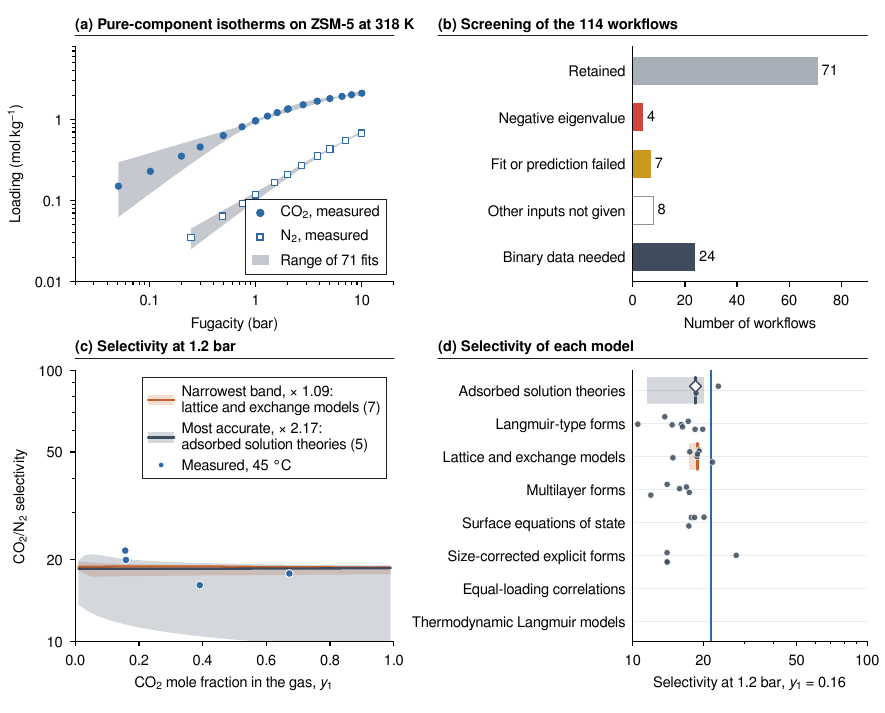}
\caption{MixIsoBench applied to CO\textsubscript{2}/N\textsubscript{2} on ZSM-5 at 318 K. (a) Pure-component isotherms and the range of the fits of the retained workflows. (b) Screening of the workflows; other inputs not given include the workflow that needs dew-point data. (c) Selectivity at 1.2 bar: consensus and band of the family with the narrowest band from the pure-component isotherms alone (orange) and of the family with the smallest selectivity error (grey), with the measured selectivities; value after $\times$, median band width $S_{84}/S_{16}$ over the analysis grid; in parentheses, number of retained models. (d) Selectivity of each retained model at 1.2 bar and $y_1 = 0.16$, by family, with the bands of the two families of (c); open diamond, IAST; blue line, measured value. Data: ref \citenum{Hefti2015}.}
\label{fig:zsm}
\end{figure}

The stability test retained most of the workflows that were run. Of the 89 workflows of 44 models run on each data set, it retained 76 workflows of 34 models for CALF-20 and 71 of 33 models for ZSM-5 at each temperature (\hyperref[tab:results]{Table~\ref*{tab:results}}, \hyperref[fig:calf]{Figures~\ref*{fig:calf}b} and \hyperref[fig:zsm]{\ref*{fig:zsm}b} and \textcolor{linkblue}{Figure~S1b}). On all three data sets, every workflow that the stability test excluded for a negative eigenvalue had positive $J_{11}$, $J_{22}$, and determinant of $J$ at the failing grid points, so these exclusions came from a strongly nonsymmetric $J$, not from a predicted phase separation. The Gibbs adsorption equation also requires a symmetric Jacobian matrix, $J_{12} = J_{21}$. Added to the stability test, the symmetry test removed 17 of the 76 retained workflows for CALF-20, 16 of 71 for ZSM-5 at 25 \textdegree C, and 17 of 71 at 45 \textdegree C. The removed workflows included the extended Langmuir and extended Sips isotherms with unequal saturation capacities, competitive Toth with a common exponent, the extended dual-site Langmuir workflows with free saturation capacities of the sites and the sequential PP workflow. All IAST workflows passed, and so did the workflows fitted with equal saturation capacities.

\begin{table}[H]
\caption{Screening results and selectivity errors for the three data sets.}
\label{tab:results}
\small
\begin{tabularx}{\textwidth}{>{\raggedright\arraybackslash}X lll}
\toprule
 & CALF-20, 25 °C & ZSM-5, 25 °C & ZSM-5, 45 °C \\
\midrule
\multicolumn{4}{l}{\textbf{Screening}} \\
Workflows run & 89 & 89 & 89 \\
Retained workflows (models) & 76 (34) & 71 (33) & 71 (33) \\
Negative eigenvalue & 5 & 6 & 4 \\
Fit or prediction failed & 1 & 5 & 7 \\
Other inputs not given & 7 & 7 & 7 \\
\addlinespace
\multicolumn{4}{l}{\textbf{Selectivity}} \\
Band width $S_{84}/S_{16}$, median (range) & 9.95 (1.96 to 18.23) & 1.55 (1.39 to 1.91) & 1.56 (1.34 to 2.01) \\
Measured selectivity inside the band & 7 of 7 & 7 of 10 & 10 of 13 \\
\multicolumn{4}{l}{$\tilde e_S$ at the data points not used for calibration or model selection} \\
\quad IAST-DSL & 0.64 & 0.32 & 0.15 \\
\quad Consensus & 0.61 & 0.12 & 0.09 \\
\quad Calibrated with 1 data point & 0.07 & 0.14 & 0.10 \\
\quad Calibrated with 2 data points & 0.05 & 0.16 & 0.10 \\
\quad Calibrated, leave-one-out & 0.06 & 0.19 & 0.12 \\
\quad Best single model, selected with 1 data point & 0.06 & 0.19 & 0.12 \\
\quad Best single model, leave-one-out & 0.04 & 0.09 & 0.17 \\
Effective number of workflows, leave-one-out & 4.4 & 3.8 & 4.0 \\
\bottomrule
\end{tabularx}

\footnotesize $\tilde e_S$ is the median of $|\ln(S_\mathrm{pred}/S_\mathrm{meas})|$. The band width is $S_{84}/S_{16}$. Calibration and model selection with 1 or 2 data points: median over all subsets of that size.
\end{table}


The most accurate workflow of each data set passed the symmetry test: segregated IAST with PP-paired DSL fits for CALF-20 ($\bar e_q$ = 0.035) and the two-dimensional equation of state with the Soave--Redlich--Kwong (SRK) form for ZSM-5 (0.072 at 25 \textdegree C, 0.060 at 45 \textdegree C). Several workflows within 0.02 of the best failed it, among them extended DSL with free fits on CALF-20 and, on ZSM-5, the heterogeneous extended Langmuir model with a uniform energy distribution and competitive Toth with a common exponent. On these data the symmetry of the Jacobian matrix did not discriminate between accurate and inaccurate models.

\subsection{Width of the consensus band}

\begin{figure}[H]
\centering
\includegraphics[width=5.90in]{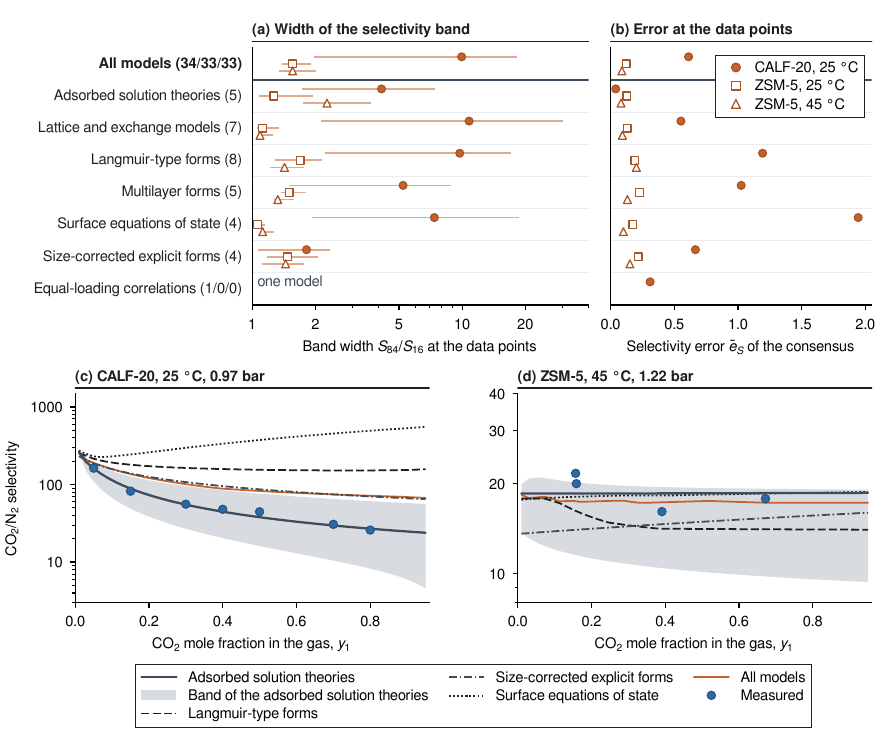}
\caption{Consensus and band of the selectivity within each model family for CO\textsubscript{2}/N\textsubscript{2} on structured CALF-20 at 298 K and on ZSM-5 at 298 and 318 K. (a) Median width $S_{84}/S_{16}$ of the family band at the measured data points, with its range (line). (b) Median selectivity error $\tilde e_S$ of the family consensus at the measured data points. Family consensus and band follow eq~\ref{eq:consensus} over the retained models of the family; in parentheses, number of retained models for CALF-20, ZSM-5 at 298 K, and ZSM-5 at 318 K. (c, d) Selectivity of the consensus of the adsorbed solution theories with its band, of three other families, and of all models, with the measured selectivities, on CALF-20 at 0.97 bar (c) and on ZSM-5 at 318 K and 1.22 bar (d; measured data points at 1.21 to 1.25 bar). Data: refs \citenum{Nguyen2022} and \citenum{Hefti2015}.}
\label{fig:family}
\end{figure}

The retained models agreed on ZSM-5 and disagreed on CALF-20. The median width of the selectivity band, $S_{84}/S_{16}$, was 1.55 and 1.56 on ZSM-5 at 25 and 45 \textdegree C, but 9.95 on CALF-20 (\hyperref[tab:results]{Table~\ref*{tab:results}} and \hyperref[fig:family]{Figure~\ref*{fig:family}a}). The band contained all seven measured selectivities on CALF-20, and 7 of 10 and 10 of 13 on ZSM-5.

On ZSM-5, the consensus predicted the measured selectivities with a median error $\tilde e_S$ of 0.12 and 0.09, against 0.32 and 0.15 for IAST with dual-site Langmuir fits. Its mean logarithmic error $\bar e_q$ (0.089 and 0.063) was within 0.02 of that of the most accurate workflow. On CALF-20, the consensus ($\tilde e_S$ = 0.61) was no more accurate than IAST with dual-site Langmuir fits (0.64), and its $\bar e_q$ of 0.31 was nine times that of the most accurate workflow (0.035). In these data sets, a narrow band coincided with an accurate consensus, and a wide band showed that the pure-component isotherms were not sufficient to predict the mixture loadings. A narrow band shows that the models agree, not that they are accurate. Every workflow without binary interaction parameters predicts the mixture loadings from the two pure-component isotherms, so an interaction between the two adsorbates that these isotherms do not contain changes the measured loadings but not the band.

The symmetry test narrowed the selectivity band in all three data sets: the median band width decreased from 9.95 to 8.13 for CALF-20 and from 1.55 to 1.35 and 1.56 to 1.26 for ZSM-5. On CALF-20 the consensus moved closer to the measured loadings ($\bar e_q$ from 0.314 to 0.268, $\tilde e_S$ from 0.61 to 0.49), and all seven measured selectivities stayed inside the band. On ZSM-5 its $\bar e_q$ changed by 0.01 or less, and the narrower band held fewer measured selectivities (6 of 10 and 8 of 13, against 7 and 10). The symmetry test thus narrowed the band to models that satisfy the symmetry condition of the Gibbs adsorption equation, and the stability test alone also retained empirical models that described these data as well.

\subsection{Consensus within each model family}

The band of all retained models mixes disagreement between families, whose models rest on different assumptions, with disagreement between the models of one family. A consensus and a band formed by eq~\ref{eq:consensus} from the models of one family separate the two (\hyperref[fig:family]{Figure~\ref*{fig:family}}, \textcolor{linkblue}{Table~S6}). Seven of the eight families had retained models on CALF-20 and six on ZSM-5 (\textcolor{linkblue}{Section~S5}).

On CALF-20, the families disagreed with each other, and most of them also disagreed within (\hyperref[fig:calf]{Figure~\ref*{fig:calf}d}). The consensus of the five adsorbed solution theories predicted the measured selectivities over the whole composition range with $\tilde e_S$ = 0.04, against 0.61 for the consensus of all models (\hyperref[fig:family]{Figure~\ref*{fig:family}c} and \textcolor{linkblue}{Figure~S3}). The other families with two or more retained models gave $\tilde e_S$ of 0.55 to 1.94. The four size-corrected explicit forms had the narrowest band, with a median width of 1.81, but their band held none of the seven measured selectivities. Agreement among the models of one family, which share their assumptions, therefore did not show that the family was accurate. On ZSM-5, the median width of the band within a family was 1.06 to 2.27, and every family consensus predicted the measured selectivities with $\tilde e_S$ of 0.23 or less (\hyperref[fig:family]{Figure~\ref*{fig:family}b},d, \hyperref[fig:zsm]{Figure~\ref*{fig:zsm}d}, and \textcolor{linkblue}{Figure~S1d}). The wide band of all models on CALF-20 was thus mainly a disagreement between families.

The adsorbed solution theories reproduced the composition dependence of the measured selectivity on CALF-20 because their mixture isotherm equations carry the nonlinearity of the pure CO\textsubscript{2} isotherm into the mixture. At 0.97 bar the measured selectivity fell by a factor of 6.3 from $y_1$ = 0.05 to 0.80, and the consensus of the adsorbed solution theories by a factor of 6.0 (\hyperref[fig:family]{Figure~\ref*{fig:family}c}). Over the CO\textsubscript{2} partial pressures of these data points, 0.049 to 0.78 bar, the ratio $q/f$ of the pure CO\textsubscript{2} isotherm fell by a factor of 8.7 as the loading reached 2.9 mol/kg, close to the largest measured loading of 3.1 mol/kg, whereas that of N\textsubscript{2} changed by 4\% (\hyperref[fig:calf]{Figure~\ref*{fig:calf}a}). In IAST with a linear N\textsubscript{2} isotherm, the selectivity is the mean of $q/f$ of the pure CO\textsubscript{2} isotherm up to the hypothetical pure-component pressure of CO\textsubscript{2} at the spreading pressure of the mixture, divided by the Henry's law constant of N\textsubscript{2},\cite{Myers1965} so it falls as the CO\textsubscript{2} loading approaches saturation. In the extended Langmuir model,\cite{Markham1931} the selectivity is the ratio of the products of saturation capacity and affinity constant of the two gases and does not depend on composition, and the consensus of the Langmuir-type forms changed by a factor of only 1.4. The other families changed by factors of 2.7 or less, and the surface equations of state predicted a selectivity that rose with the CO\textsubscript{2} mole fraction, opposite to the measured trend (\textcolor{linkblue}{Figure~S3}).

On ZSM-5, the CO\textsubscript{2} isotherm was closer to linear over the partial pressures of the data points at 1.2 bar ($q/f$ fell by a factor of 2.0 at 298 K and 1.7 at 318 K; \hyperref[fig:zsm]{Figure~\ref*{fig:zsm}a} and \textcolor{linkblue}{Figure~S1a}), the measured selectivity did not change systematically with composition, and every family predicted a selectivity that changed by 14\% or less between $y_1$ = 0.15 and 0.67. The families thus agreed where the pure-component isotherms were close to linear over the conditions of the mixture and disagreed where one gas approached saturation and the other did not. On these data, the accurate family in that case was the one whose mixture isotherm equations use the whole pure-component isotherm through the spreading pressure, although one adsorbent is not enough to make this a rule. The family with the narrowest band, which can be found from the pure-component isotherms alone (\hyperref[fig:calf]{Figure~\ref*{fig:calf}c} and \hyperref[fig:zsm]{Figure~\ref*{fig:zsm}c}), had $\tilde e_S$ of 0.17 and 0.09 on ZSM-5, against 0.12 and 0.09 for the consensus of all models, but was an inaccurate family on CALF-20 (\textcolor{linkblue}{Section~S5}). For a user, the spread between the family consensuses shows how much a prediction depends on the assumptions of the model, and the band within a family how much it depends on the variant and the pure-component isotherm fit.

\subsection{Calibration of the consensus}

Measured binary data points improved the prediction only where the band was wide. On CALF-20, one measured binary data point reduced the selectivity error at the other data points from 0.61 for the consensus to 0.07 for the calibrated consensus. Two data points gave 0.05, and all data points but one gave 0.06 (\hyperref[tab:results]{Table~\ref*{tab:results}}). A single model selected with one data point was as accurate (0.06). On ZSM-5, where the band was already narrow, calibration did not improve the consensus: with one data point the error was 0.14 and 0.10 at 25 and 45 \textdegree C, against 0.12 and 0.09 without calibration. A single model selected with one data point gave 0.19 and 0.12. With all data points but one, the weights of the calibrated consensus spread over an effective number of 3.8 to 4.4 workflows, so the calibrated consensus still combined several models. The symmetry test changed the selectivity errors after calibration with one data point by 0.009 or less.

\subsection{Comparison with the source papers}

\begin{figure}[H]
\centering
\includegraphics[width=5.90in]{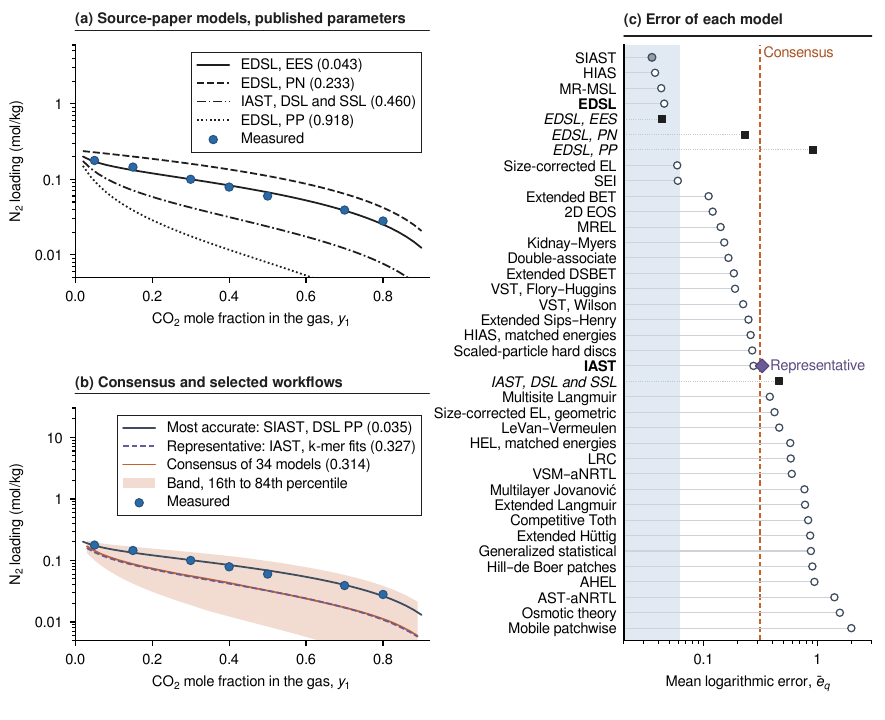}
\caption{Source-paper and benchmark models against the measured binary loadings on CALF-20 at 0.97 bar. (a) N\textsubscript{2} loading from the source-paper models with the published parameters. (b) N\textsubscript{2} loading from the consensus with its band, the most accurate workflow, and the representative workflow. (c) $\bar e_q$ of each model in the consensus at its most accurate workflow (circles; filled, most accurate model) and of each source-paper model with the published parameters (squares, in italics below the bold label of its model); diamond, representative workflow; dashed line, consensus; shaded strip, estimated uncertainty of the data. Values in parentheses, $\bar e_q$ at the seven measured data points. Abbreviations: 2D EOS, two-dimensional equation of state; AHEL, heterogeneous extended Langmuir with a uniform energy distribution; AST, adsorbed solution theory; aNRTL, adsorption non-random two-liquid model; BET, Brunauer--Emmett--Teller; DSBET, dual-site BET; EDSL, extended dual-site Langmuir; EL, extended Langmuir; HEL, heterogeneous extended Langmuir; k-mer, linear molecule on $k$ adjacent sites of a one-dimensional lattice; LRC, loading-ratio correlation; MREL, multiregion extended Langmuir; MR-MSL, multiregion multisite Langmuir; PN, perfect negative correlation; PP, perfect positive correlation; SEI, segregated explicit isotherm; SIAST, segregated IAST; VSM, vacancy solution model; VST, vacancy solution theory. Data: ref \citenum{Nguyen2022}.}
\label{fig:source}
\end{figure}

The source papers of both data sets compared mixture isotherm models with their binary measurements, and the benchmark repeated these comparisons. Nguyen et al.\cite{Nguyen2022} fitted a DSL isotherm to CO\textsubscript{2} and a single-site Langmuir (SSL) isotherm to N\textsubscript{2} on structured CALF-20, and compared IAST with three extended DSL schemes, PP, PN, and EES, which pair the N\textsubscript{2} sites with the CO\textsubscript{2} sites in different ways. With the published parameters, at the seven binary data points from breakthrough at 0.97 bar and 295.15 K, EES gave mean logarithmic errors of 0.008 for CO\textsubscript{2} and 0.072 for N\textsubscript{2} and a median selectivity error of 0.044 (\hyperref[fig:source]{Figure~\ref*{fig:source}a}, \textcolor{linkblue}{Table~S5}). IAST with the same fits predicted the CO\textsubscript{2} loading with a mean logarithmic error of 0.005 but underpredicted the N\textsubscript{2} loading at all seven data points, by a factor of 1.4 to 3.6, PN overpredicted it, and PP underpredicted it. These results reproduce the conclusions of the source paper at its single total pressure.

Four benchmark models predicted the measured loadings at 298.15 K as accurately as EES (0.043, \hyperref[fig:source]{Figure~\ref*{fig:source}a} and c): segregated IAST with PP-paired DSL fits (0.035), the heterogeneous ideal adsorbed solution (HIAS) model with a binomial energy distribution (0.038), the multiregion multisite Langmuir model (0.043), and extended DSL with free fits and PP site pairing (0.045). These differences are smaller than the uncertainty of the data. The loadings from the breakthrough and volumetric measurements agree to approximately 3\% for CO\textsubscript{2} and 10\% for N\textsubscript{2}, and the 3 K difference in temperature changes the loadings by a similar amount; the mean of $\ln 1.03$ and $\ln 1.10$, 0.062, is shaded in \hyperref[fig:source]{Figure~\ref*{fig:source}c}. The five models come from three families and all treat CALF-20 as energetically heterogeneous, so that CO\textsubscript{2} and N\textsubscript{2} have different relative affinities on different sites. IAST assumes a single ideal adsorbed solution and underpredicted the N\textsubscript{2} loading, by a factor of 1.9 with the benchmark DSL fits and 2.4 with the published fits.

The agreement of the site-pairing models depends on parameters that the pure-component isotherms do not determine. The EES prediction depends on the saturation capacity of the low-affinity CO\textsubscript{2} site, $q_{sd}$, which the pure CO\textsubscript{2} isotherms to 1.14 bar do not determine: with $q_{sd}$ fixed between 2 and 20 mol/kg, the root-mean-square deviation of the CO\textsubscript{2} fit changed only from 0.044 to 0.042 mol/kg, whereas the mean logarithmic error of the EES prediction ranged from 0.05 to 0.26. With the gravimetric isotherms to 6 bar added and all temperatures fitted with one isosteric heat for each gas, the sequential EES workflow, which follows the fitting procedure of Nguyen et al., gave 0.065 at 295.15 K, against 0.040 for the published parameters (\textcolor{linkblue}{Table~S5}). The N\textsubscript{2} isotherms are almost linear to 1.14 bar. Fitted at 298.15 K alone, the N\textsubscript{2} DSL isotherm became two identical sites with a saturation capacity of 5.1 mol/kg each. Fitted to all temperatures at once with a temperature-independent adsorption energy for each site, it became a single site with a saturation capacity of 4.9 mol/kg, and the mean logarithmic error at 298.15 K rose from 0.035 to 0.49 for segregated IAST and from 0.045 to 0.84 for extended DSL with free fits. Only the binary data could therefore distinguish these models, both in the source paper, where Nguyen et al.\ chose EES with the measured N\textsubscript{2} loadings, and in the benchmark, where a model selected with one binary data point had a median selectivity error of 0.06 at the validation data points (\hyperref[tab:results]{Table~\ref*{tab:results}}). The wide band of the CALF-20 consensus (\hyperref[fig:family]{Figure~\ref*{fig:family}a}) indicates this dependence from the pure-component isotherms alone.

On ZSM-5, Hefti et al.\cite{Hefti2015} predicted the binary loadings with an empirical extension of the Sips isotherm and with IAST, and reported that IAST describes the binary data at all conditions. With the published parameters, the benchmark reproduced their comparison: IAST predicted the CO\textsubscript{2} loadings within 3.3\% but underpredicted the N\textsubscript{2} loading at all data points, with mean logarithmic errors of 0.106 at 45 \textdegree C and 0.154 at 25 \textdegree C (\textcolor{linkblue}{Section~S6}, \textcolor{linkblue}{Figures~S2} and \textcolor{linkblue}{S4}, \textcolor{linkblue}{Table~S5}). The two-dimensional equation of state with the SRK form was the most accurate benchmark workflow ($\bar e_q$ = 0.060 and 0.072), and the consensus was within 0.02 of it (0.063 and 0.089). The benchmark thus supports the conclusion of the source paper that the adsorbed CO\textsubscript{2}/N\textsubscript{2} mixture on ZSM-5 is close to ideal, with the qualification that IAST underpredicted the N\textsubscript{2} loading at most data points with most pure-component isotherm equations.

\section{Conclusions}

MixIsoBench makes the prediction of binary gas adsorption from pure-component isotherms automated and reproducible. Its open library holds 64 mixture isotherm models published since 1931, each implemented from its source paper and tested against it, and runs them as 114 workflows on the same pure-component isotherms. The 19 errors and inconsistencies found in the source papers, six of them misprinted equations, show that an implementation from the printed paper alone can differ from the published results. Run together, the models show through a wide band that the pure-component isotherms are not sufficient to predict the mixture loadings, and through a narrow band that the models agree, which does not by itself show that they are accurate. For CO\textsubscript{2}/N\textsubscript{2} on ZSM-5 the band was narrow, and the consensus was within 0.02 in mean logarithmic error of the most accurate workflow. On CALF-20 the band was wide, mainly because the model families disagreed where CO\textsubscript{2} approached saturation and N\textsubscript{2} did not. The adsorbed solution theories predicted the measured selectivities with a median error of 0.04, and one measured binary data point reduced the selectivity error of the consensus from 0.61 to 0.07. The symmetry that the Gibbs adsorption equation requires narrowed the band but did not discriminate between accurate and inaccurate models. These results rest on one gas pair, two adsorbents, and dry gases. The library is open, so models published later and binary data for other gas pairs, including humid gases, can be tested in the same way. We will continue to add models and to extend the command-line tool and the workbench, to make multicomponent adsorption modeling more accessible to experimentalists who measure adsorption and to researchers in related fields.

\section{Data and Software Availability}

MixIsoBench, with its workflow and source tables, its test suite, and the workbench, is available at \url{https://github.com/Chung-Research-Group/MixIsoBench} under the MIT License. The workbench also runs in a web browser at \url{https://chung-research-group.github.io/MixIsoBench/}. This work used version 0.2.0 (commit d0340b3). The CALF-20 data of the benchmark are in the examples folder of the repository, together with the script that reads them from the Supporting Information of Nguyen et al.\cite{Nguyen2022} The ZSM-5 data were taken from the supplementary tables of Hefti et al.\cite{Hefti2015} and converted to absolute loadings as described in the Computational Methods.

\section{Supporting Information}

The Supporting Information is appended after the references. It contains the literature search (\textcolor{linkblue}{Section~S1}); thermodynamic consistency conditions for a binary mixture isotherm model (\textcolor{linkblue}{Section~S2}); error metrics of the workbench (\textcolor{linkblue}{Section~S3}); conversion of the ZSM-5 data to absolute loadings (\textcolor{linkblue}{Section~S4}); families with retained models and the choice of a family without binary data (\textcolor{linkblue}{Section~S5}); comparison with the source paper on ZSM-5 (\textcolor{linkblue}{Section~S6}); pure-component isotherm parameters of CALF-20, published and refitted (\textcolor{linkblue}{Table~S1}); errors and inconsistencies found in the source papers and their treatment (\textcolor{linkblue}{Table~S2}); models and workflows of the library by family (\textcolor{linkblue}{Table~S3}); functions of the workbench (\textcolor{linkblue}{Table~S4}); models of the source papers evaluated against the measured binary loadings (\textcolor{linkblue}{Table~S5}); consensus and band of the selectivity within each model family (\textcolor{linkblue}{Table~S6}); MixIsoBench applied to ZSM-5 at 25 \textdegree C (\textcolor{linkblue}{Figure~S1}); models of the source paper and of the benchmark for ZSM-5 at 25 \textdegree C (\textcolor{linkblue}{Figure~S2}); selectivity of the retained models of each family (\textcolor{linkblue}{Figure~S3}); models of the source paper and of the benchmark for ZSM-5 at 45 \textdegree C (\textcolor{linkblue}{Figure~S4}).

\section{Author Contributions}

Yongchul G. Chung: Conceptualization, Data curation, Formal analysis, Funding acquisition, Investigation, Methodology, Project administration, Resources, Software, Supervision, Validation, Visualization, Writing -- original draft, Writing -- review \& editing. Tyler R. Josephson: Formal analysis, Writing -- review \& editing.

\section{Acknowledgments}

This work was supported by the National Research Foundation of Korea (NRF) grant funded by the Korea government (Ministry of Science and ICT, MSIT) (RS-2024-00449431). Claude (Anthropic) was used to create the MixIsoBench repository and to extract the mixture isotherm models from the literature, as described in the Computational Methods.

\bibliography{refs}

\clearpage
\includepdf[pages=-]{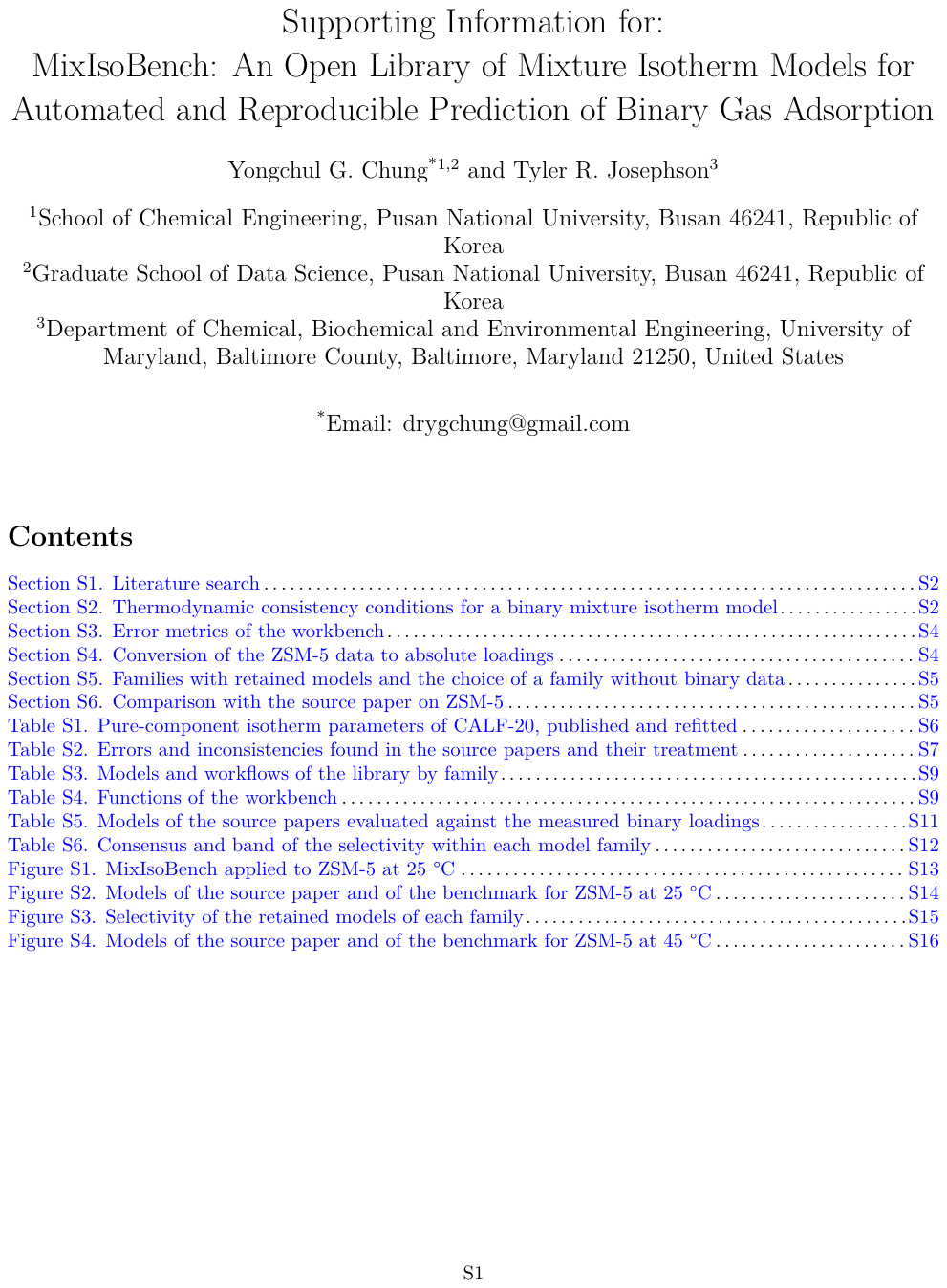}
\end{document}